\pdfoutput=1
\documentclass[aps, prl, 10pt, twocolumn, preprintnumbers, floatfix]{revtex4-2}
\usepackage[colorlinks=true,breaklinks=true]{hyperref}
\usepackage[dvipsnames]{xcolor}
\definecolor{linkblue}{HTML}{1F4E9C}
\definecolor{markviolet}{HTML}{6250D6}
\hypersetup{linkcolor=linkblue,citecolor=linkblue,urlcolor=markviolet,pdftitle={Why Fast Flavor Waves Depolarize},pdfauthor={Basudeb Dasgupta}}
\usepackage{amsmath,amssymb,amsfonts,bm,microtype,graphicx,orcidlink,fontawesome5}
\graphicspath{{./figs/}}
\newcommand{\dd}{\mathrm{d}}
\newcommand{\ii}{\mathrm{i}}
\newcommand{\vP}{\mathbf{P}}
\newcommand{\vH}{\mathbf{H}}
\newcommand{\ethree}{\hat{\mathbf e}_3}
\newcommand{\band}{\mathcal{B}}
\newcommand{\NB}{N_{\band}}

\begin{document}

\title{Why Fast Flavor Waves Depolarize}

\author{Basudeb Dasgupta\,\orcidlink{0000-0001-6714-0014}}
\affiliation{Tata Institute of Fundamental Research, Homi Bhabha Road, Mumbai, 400005, India}
\email{bdasgupta@theory.tifr.res.in}

\begin{abstract}
Simulations of dense neutrino gases with an angular crossing, as in supernovae and neutron-star mergers, find either an oscillating flavor pendulum or a steady depolarized end state. We connect the two by picturing each neutrino as a spin driven by waves of the transverse flavor field. The pendulum breaks because unstable modes grow while it waits near the top, as we show for two velocity beams. Two beams are integrable and, we argue, only dephase, whereas a velocity continuum can depolarize, subject to a window criterion that we estimate. For a weak instability at a shallow crossing, the end state follows in closed form from the initial distribution.
\end{abstract}

\date{12 December 2026}
\maketitle

{\bf \emph{Introduction.}}---Neutrinos in a collapsing star or a neutron-star merger are dense enough to appreciably forward-scatter off one another. The resulting refraction couples their flavor evolution, which shows remarkable collective effects~\cite{Pantaleone:1992eq,Samuel:1993uw,Duan:2010bg,Richers:2022zug,Volpe:2023met,Johns:2025mlm,Fiorillo:2026gzy}. The angular distribution of their lepton number can change sign with direction and produce a fast instability, growing on the scale $\mu^{-1}=(\sqrt2G_Fn_\nu)^{-1}$, typically smaller than a centimeter, set by the neutrino density~\cite{Sawyer:2005jk,Sawyer:2015dsa,Chakraborty:2016lct,Dasgupta:2016dbv}.
Hydrodynamic simulations do not resolve this scale, so the end state must be predicted analytically.

In some idealized settings, such as a homogeneous gas, the flavor distribution moves like a particle released near the top of a potential hill, as first shown for four beams~\cite{Dasgupta:2017oko}, or like an inverted pendulum~\cite{Johns:2019izj}: it swings away from the unstable state and comes back, periodically and forever~\cite{Padilla-Gay:2021haz}. Simulations of a gas that varies along at least one spatial direction find instead that the swings eventually die out and the gas settles into a quasi-steady end state~\cite{Bhattacharyya:2020dhu}. The flavor is then fully mixed on the side with less lepton number, the ``minority'' side, and partly mixed on the other, the ``majority'' side. In earlier work we found this end state~\cite{Bhattacharyya:2020dhu}, described it as depolarization by analogy with the relaxation of coarse-grained parcels of spins in a magnet, and estimated how, when, and to what extent it occurs~\cite{Bhattacharyya:2020jpj}. Several groups have since found it in simulations~\cite{Wu:2021uvt,Richers:2021nbx,Richers:2021xtf,Richers:2022bkd,Zaizen:2023ihz} and in a global simulation~\cite{Nagakura:2022kic}, and turned it into prescriptions~\cite{Bhattacharyya:2022eed,Zaizen:2022cik,Xiong:2023vcm,Richers:2024zit,Goimil-Garcia:2025ozm}, now used in supernova and merger models~\cite{Xiong:2024pue,Wang:2025nii}.

Recent work has sharpened both pictures. Flavor waves have been studied in their own right~\cite{Duan:2008fd,Martin:2019gxb}, as exact nonlinear solutions, first by Duan et al.~\cite{Duan:2021woc} and later~\cite{Fiorillo:2023hlk,Liu:2025muc}, and as quasiparticles~\cite{Fiorillo:2025npi}. Liu et al.\ found that a two-beam simulation shows the pendulum with one unstable mode and relaxes in some other cases~\cite{Liu:2025muc}. After the early dispersion- and plasma-motivated works on fast conversions~\cite{Izaguirre:2016gsx,Capozzi:2017gqd,Yi:2019hrp}, Fiorillo and Raffelt developed a theory of the flavor plasma~\cite{Fiorillo:2024bzm}, including a quasi-linear theory~\cite{Fiorillo:2024qbl}, which they integrated numerically to reproduce the end state of simulations~\cite{Fiorillo:2026byh}. Johns has described the end state as a stable mixing equilibrium, the state of maximum entropy of the coarse-grained flavor content at fixed conserved quantities~\cite{Johns:2023jjt}, an idea that led him and coworkers to a transport theory, miscidynamics~\cite{Johns:2023jjt,Johns:2025yxa}.

\begin{figure}[t]
\includegraphics[width=\columnwidth]{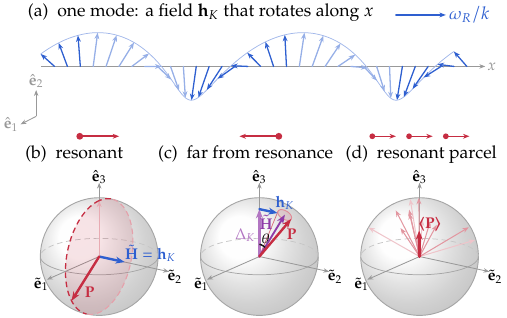}
\caption{Spins driven by waves, in flavor space, with $\ethree$ along lepton number. (a) One mode $\mathbf h_K$, shown in the shifted variables as $e^{\ii(kx-\omega t)}$, with its phase velocity $\omega_R/k$ (blue arrow); the arrows below show the velocities of the neutrinos in the next three panels, drawn in the corotating frame, where $\mathbf h_K$ is static; (b) a resonant $\vP$ precesses in the shaded plane perpendicular to $\mathbf h_K$; (c) far from resonance $\vP$ precesses on a narrow cone about $\tilde{\mathbf H}$, tilted by $\theta$; (d) the spins of a resonant parcel (one velocity, many initial positions $x_0$), driven by the overlapping modes of a velocity continuum; their average $\langle\vP\rangle$ shrinks along $\ethree$.}
\label{fig:spins}
\end{figure}

These pictures describe the same instability but do not yet explain why one leads to the other. Why should a pendulum give way to the end state, why do some systems relax and others not, and how does the end state follow from the initial distribution? In this \emph{Letter} we outline the answers to these questions within one picture, shown in Fig.~\ref{fig:spins}, in which each neutrino is a spin and the unstable modes are the waves that drive it. A companion paper~\cite{Dasgupta:2026prd} gives significantly more~detail.

{\bf \emph{Physical picture.}}---In one dimension, we follow the two-flavor vector $\vP$ that encodes $\nu_e-\nu_\mu-\bar\nu_e+\bar\nu_\mu$ content~\cite{Chakraborty:2016lct}, for $\nu$ and $\bar\nu$ with velocity $v$ at position $x$. In the fast limit, where we neglect the vacuum oscillation frequency, it obeys
\begin{equation}
(\partial_t+v\,\partial_x)\vP=(\vP_0-v\,\vP_1)\times\vP,
\label{eq:eom}
\end{equation}
with $\vP_n=\int_{-1}^1\dd v\,v^n\vP$, in units $\mu=1$.   
Each flavor vector is thus a spin that advects along $x$ at its fixed velocity~$v$ and precesses about the field $\vH=\vP_0-v\,\vP_1$ made by all the neutrinos at that point. Initially every flavor vector and the field point along $\pm\ethree$. The longitudinal component $M=\vP\cdot\ethree$ is the flavor lepton number, interpreted as the local time-dependent magnetization, which initially equals the lepton-number distribution $G(v)$. We restrict ourselves to a single crossing, where $G$ changes sign, and write $I_\pm=\int_{G\gtrless0}\dd v\,|G|$ for the lepton numbers on the majority and minority sides. The driving field~$\vH=(M_0-vM_1)\ethree+\mathbf h$ has a longitudinal part depending on the first two moments $M_n=\int\dd v\,v^nM$ and a transverse part $\mathbf h$.

The transverse field is composed of modes, $\mathbf h=\sum_K\mathbf h_K$; this holds at all times. Within the linear regime $\mathbf h_K\propto\nobreak e^{\ii(Kx-\Omega t)}$, with $\Omega=\Omega_R+\ii\gamma$ set by the initial distribution~$G$ and independent of $x$ and $t$, and the unstable modes grow at the rate $\gamma>0$. A periodic box of length $L$ admits only the wavenumbers $K=2\pi n/L$. The wavenumbers at which the initial gas is unstable form the ``band''~$\band$, of total length $|\band|$, which exists if and only if $G$ has a crossing~\cite{Morinaga:2021vmc,Dasgupta:2021gfs,Dasgupta:2025quc}, and the box holds about $\NB=L|\band|/2\pi$ band modes, adjustable by changing $L$~\cite{Liu:2025muc}.

 We follow the modes beyond linear theory, until they saturate, and assume a shallow crossing, $I_-\ll I_+$~\cite{Yi:2019hrp}, which allows two simplifications. First, the longitudinal field stays close to its initial value, $G_0-vG_1$ with $G_n=\int\dd v\,v^nG$. This is assumed for weak instabilities in Ref.~\cite{Fiorillo:2026att} and was anticipated in Ref.~\cite{Bhattacharyya:2020jpj}; we argue here that the longitudinal field is an integral over velocities, so it changes only by the lepton number that changes on each side, which conservation limits to about~$2I_-$. 
Second, as in quasi-linear theory~\cite{Vedenov:1961,Drummond:1962} for a flavor plasma~\cite{Fiorillo:2024qbl}, each mode responds to the box-averaged distribution and evolves on its own. Only its growth rate~$\gamma$ changes. The frequency $\Omega_R$ should change only at order $I_-/I_+$, but $\gamma$, set by the resonant minority neutrinos~\cite{Fiorillo:2026att}, changes by order one as they depolarize.

A single mode $\mathbf h_K$ rotates about $\ethree$ along $x$. Along the path of a neutrino of velocity $v$ it rotates at the rate~${Kv-\Omega_R}$, while the longitudinal field makes the neutrino precess at $G_0-vG_1$. In the frame corotating with~$\mathbf h_K$ along this path, as in magnetic resonance, $\mathbf h_K$ is static and the neutrino precesses about $\tilde\vH=\Delta_K\ethree+\mathbf h_K$: its longitudinal field is now the ``detuning'' $\Delta_K=\omega_R-kv$, the difference of the two rates. Here $\omega_R=\Omega_R+G_0$ and~$k=K+G_1$ are the frequency and wavenumber shifted to absorb the longitudinal field~\mbox{\cite{Izaguirre:2016gsx,Capozzi:2017gqd}} (End Matter), and in these variables the mode moves at the phase velocity~$\omega_R/k$ [Fig.~\ref{fig:spins}(a)]. This has three consequences. First, a neutrino with the same velocity as the wave,~$v=\omega_R/k$, has $\Delta_K=0$ and precesses about the static transverse field~$\mathbf h_K$, repeatedly turning over [Fig.~\ref{fig:spins}(b)]; this neutrino is resonant~\cite{Fiorillo:2024bzm}. Since the mode grows at the rate $\gamma$, the resonance has a width $\gamma/|k|$ in velocity~\cite{Fiorillo:2026att}. Second, far from resonance, for $|\Delta_K|\gg|\mathbf h_K|$, as the wave~$\mathbf h_K$ grows, the spin is adiabatically dragged by $\tilde\vH$ and is tilted by the angle~$\theta\simeq|\mathbf h_K|/|\Delta_K|$ [Fig.~\ref{fig:spins}(c)]. The tilting is reversible. Third, consider a ``parcel'': resonant neutrinos of one velocity at different positions $x_0$. Its transverse part averages to zero over $x_0$, which makes transverse ($T_2$) relaxation trivial, and with many modes its average lepton number is a sum of many oscillating terms. For a discrete set of velocities this sum dephases but can grow back. If the velocities form a continuum and the modes overlap, the frequencies of these terms, the detunings $\Delta_K$, form a continuum, and the sum decays irreversibly. This is depolarization [Fig.~\ref{fig:spins}(d)].

{\bf \emph{Why the pendulum breaks.}}---Consider a single ``main'' mode $K$ seeded with a small amplitude $\varepsilon$. It grows, makes a brief large pendulum-like swing, returns close to the initial state, and waits for a time
\begin{equation}
T_{\rm wait}\simeq\frac{2}{\gamma}\ln\frac{1}{\varepsilon}
\label{eq:wait}
\end{equation}
before the next swing, a wait that grows only logarithmically as the seed is reduced~\cite{Dasgupta:2017oko}. During the wait the gas is the original unstable gas to accuracy $\varepsilon$, so every other mode, e.g., a ``sideband'' mode at $K\pm q$, grows at its linear rate, as if the main mode were not there. The swing is brief, but imparts an impulse, and the sideband retains a fraction $\kappa$ of what free growth over the period would give, its ``return fraction''. Over one period $T$ a sideband therefore grows at the average rate
\begin{equation}
\lambda(q)=\gamma_{\rm sb}(q)-\frac{\ln[1/\kappa(q)]}{T},
\label{eq:lam}
\end{equation}
with $\gamma_{\rm sb}$ the larger of the linear rates of $K+q$ and $K-q$. This form holds wherever the sideband grows, i.e., where $\kappa\,e^{\gamma_{\rm sb}T}\gg1$.

\begin{figure}[t]
\includegraphics[width=\columnwidth]{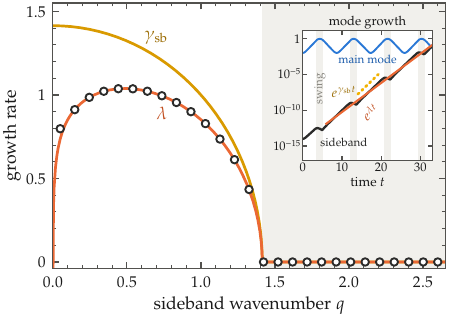}
\caption{Period-averaged growth rate $\lambda(q)$ of a sideband on the two-beam pendulum ($a=2b=1$, seed $10^{-3}$, main mode at the band peak): Eq.~\eqref{eq:lam} (orange) against numerics (symbols), below the naive linear rate $\gamma_{\rm sb}$ (gold); nothing grows outside the band (shaded). Inset: a sideband (black) on the main mode (blue) in a two-beam simulation. It grows at $\gamma_{\rm sb}$ during each wait (gold dotted, offset), decays during the swing (shaded), and on average grows as $e^{\lambda t}$ (orange).}
\label{fig:sideband}
\end{figure}

For two beams, $G=a\,\delta(v-1)-b\,\delta(v+1)$~\cite{Chakraborty:2016lct,Fiorillo:2024qbl}, we can find the return fraction exactly. A mode of wavenumber $K$ grows at $\gamma=\sqrt{4ab-k^2}$, with $k=K+a+b$, and we label it by an angle $\vartheta$ between $0$ and $\pi$, writing $k=2\sqrt{ab}\cos\vartheta$ and $\gamma=2\sqrt{ab}\sin\vartheta$. In the limit of a small seed the pendulum is a single swing with an infinitely long wait until the next~\cite{Dasgupta:2017oko}, like a soliton~\cite{Fiorillo:2023hlk}. A sideband passes through this swing multiplied only by a transmission factor, and the return fraction is exactly (End Matter)
\begin{equation}
\kappa=\frac{\sin^2[(\vartheta_K-\vartheta_s)/2]}{\sin^2[(\vartheta_K+\vartheta_s)/2]},
\label{eq:kappa}
\end{equation}
where $\vartheta_K$ and $\vartheta_s$ belong to the main mode and the faster sideband. For small $q$ it is $\simeq ab\,q^2/{\gamma^4}$, with $\gamma$ the rate of the main mode, and its zero at $q=0$ is easy to guess. At~$q=0$ the sideband is merely the pendulum shifted in time. After each swing the lepton number returns, and since the length of each flavor vector stays constant, the transverse part shrinks back to the size of the seed. Thus~$\kappa(0)=0$ as $\varepsilon\to0$. Figure~\ref{fig:sideband} compares Eq.~\eqref{eq:lam}, with~$\kappa$ from Eq.~\eqref{eq:kappa}, against numerics.

Presumably also beyond two beams, by the $\kappa(0)\to0$ argument, the pendulum suppresses its nearest neighbors. So the fastest sideband sits at a finite $q_*$, while any other band mode grows by a factor $\kappa\,e^{\gamma_{\rm sb}T}\propto\kappa\,\varepsilon^{-2\gamma_{\rm sb}/\gamma}$ in each period and can soon break the pendulum. In a velocity continuum a single wave is estimated to last about $k^2/\gamma^2$ swings~\cite{Fiorillo:2026att}, which is many when $\gamma\ll|k|$; we expect sidebands to break it sooner.

{\bf \emph{Depolarization window.}}---Whether the pendulum depolarizes depends on the spread of velocities. For two beams, Eq.~\eqref{eq:eom} has infinitely many conserved quantities: the same equations describe the polarizations of two light beams counter-propagating in a medium with a cubic nonlinearity~\cite{Tratnik:1987ps,Zakharov:1987pd}, which is known to be integrable~\cite{Zakharov:1987pd,Zakharov:1973pp}. Two beams in a box can dephase, i.e., their box averages can fall as many modes beat against each other, as in the simulations of Ref.~\cite{Liu:2025muc}. We believe that they cannot strictly depolarize. A beam has a single velocity and responds coherently instead of relaxing. Depolarization thus needs three things. The gas must extend in space so that parcel members have different initial positions. It must hold many modes, so that these members are driven with different phases; with a single mode they share one lepton number, which only oscillates. And the velocities must form a continuum, so that the beating of the modes does not show recurrence.

In a box, the requirements of many modes and of a velocity continuum give two quantitative conditions. Both assume a weak instability, $\gamma<|k|$, so that the resonances are narrow. First, the box's discrete modes must overlap, so that the sum over modes acts like an integral. We define $S$ as the range of resonant velocities~$v_r=\omega_R/k$ of the modes that grow at more than half the maximal rate. Roughly $\NB$ modes share the unstable range, so neighboring resonances lie roughly $S/\NB$ apart, and they overlap when the resonance width exceeds this spacing,~$\gamma/|k|\gtrsim S/\NB$. Second, the neutrinos resonant with the fastest modes, which have different velocities, must be rotated at clearly different rates. Their detunings from a given mode are spread over $|k|S$, and detunings closer than $\gamma$ act similarly, so this requires $|k|S\gtrsim\gamma$. Together,
\begin{equation}
\frac{S}{\NB}\lesssim\frac{\gamma}{|k|}\lesssim S,
\label{eq:window}
\end{equation}
with $\gamma$ and $k$ those of the fastest mode. The left inequality makes quantitative the dephasing to which the relaxation of many-mode simulations was attributed in Refs.~\mbox{\cite{Bhattacharyya:2022eed,Liu:2025muc}}, and which was likened in the latter to overlapping resonances in a plasma. The right one is the condition for quasi-linear saturation rather than trapping~\cite{Vedenov:1961}, here a pendulum, in the flavor form of Ref.~\cite{Fiorillo:2026att},~$\gamma\,\tau_{\rm corr}\lesssim1$, where $1/\tau_{\rm corr}$, the rate at which resonant neutrinos lose coherence with a wave packet, is about the detuning spread~$|k|S$ above. Simulations are consistent with both inequalities, with constants of about~$2$ (End Matter).

In a supernova or a merger the first condition is easily met. The role of $L$ is played by the length over which the distribution is nearly uniform; this is kilometers vs.\ $\mu^{-1}$ of a centimeter or less, so even a band as narrow as $|\band|\sim0.1\,\mu$ holds $\NB\gtrsim10^3$ modes. The pendulum is therefore a property of small periodic boxes. Whether a region depolarizes is then decided by its distribution, through the right inequality, provided the waves grow before they are carried out of the region, $L\gg|v_{\rm gr}|/\gamma$ with $v_{\rm gr}$ their group velocity, which kilometers allow even for a convective instability~\cite{Capozzi:2017gqd,Yi:2019hrp}.

\begin{figure}[t]
\includegraphics[width=\columnwidth]{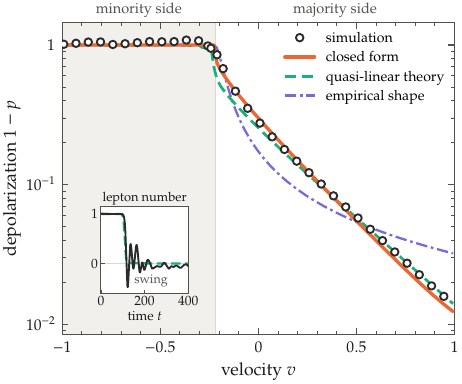}
\caption{End state of a simulation with $G=e^{-2(1-v)^2}-0.05$, from the family of Ref.~\cite{Fiorillo:2026byh}: $1-p$ for the simulation, the closed form of Eq.~\eqref{eq:closed} exponentiated as $p=e^{-c\,\Phi}$, integrated quasi-linear theory of Eq.~\eqref{eq:qlt}, and the empirical shape of Ref.~\cite{Xiong:2023vcm}. The minority side is shaded. Inset: minority lepton number, relative to its initial value, in the simulation (solid) and in quasi-linear theory (dashed).}
\label{fig:closed}
\end{figure}

{\bf \emph{Depolarization profile.}}---If both inequalities of Eq.~\eqref{eq:window} hold, the gas relaxes in most of our simulations, and for a weak instability at a shallow crossing its end state follows from $G$ alone. Consider a parcel [Fig.~\ref{fig:spins}(d)]. To second order in the field, the parcel average removes the cross terms between modes, independent of phases (as in Ref.~\cite{Johns:2025yxa}), since $\langle e^{\ii(K-K')x_0}\rangle=\delta_{KK'}$ over the box and there is one growing mode per $K$ (End Matter); beyond this order we assume random phases. The lepton number of the parcel then relaxes at the rate given by Fermi's golden rule, the drive power times a Lorentzian in the~detuning,
\begin{equation}
\partial_t\langle M\rangle=-\Gamma\langle M\rangle,\qquad \Gamma=\sum_K\frac{|\mathbf h_K|^2\,\gamma_K}{\Delta_K^2+\gamma_K^2},
\label{eq:qlt}
\end{equation}
where $\langle M\rangle=\tfrac1L\int\dd x\,M$ is the parcel average of the lepton number, i.e., its average over the box at fixed velocity, whose initial value is $G$. This is Bloch spin relaxation, the longitudinal ($T_1$) relaxation of the magnetization of a parcel of spins under a fluctuating drive, familiar from magnetic resonance~\cite{Bloch:1946zza,Bloembergen:1948}. It is also the quasi-linear equation of Ref.~\cite{Fiorillo:2026byh}. Here it follows from single neutrinos, each a spin driven by the waves, by an explicit coarse graining over a parcel. Integrating Eq.~\eqref{eq:qlt} needs the power of each mode, which grows as $\partial_t|\mathbf h_K|^2=2\gamma_K|\mathbf h_K|^2$, with $\Omega_K$ and $\gamma_K$ recomputed from the dispersion relation of $\langle M\rangle$ at time $t$. In a periodic box this costs about as much as solving Eq.~\eqref{eq:eom} directly~\cite{Fiorillo:2026byh}. We show below that, for a shallow crossing, it reduces to a few integrals over the initial distribution $G$.

Two facts constrain the extent of depolarization. First,~$\Gamma\ge0$ while waves grow, and fast waves continue to grow as long as a crossing exists~\cite{Morinaga:2021vmc,Dasgupta:2025quc,Zaizen:2022cik}, until the minority side is fully depolarized~\cite{Bhattacharyya:2020jpj,Zaizen:2022cik,Fiorillo:2026byh}. Second, lepton number is conserved. Let $p=\lim_{t\to\infty}\langle M\rangle/G$ be the fraction of its lepton number surviving at velocity $v$. In quasi-linear theory the minority side loses all of $I_-$, so the majority side loses $\int_{G>0}\dd v\,(1-p)\,G=I_-$, fixing the normalization~\cite{Bhattacharyya:2020jpj,Zaizen:2022cik}.

The depolarization profile on the majority side follows from the tilt angle $\theta$ of Fig.~\ref{fig:spins}(c). A neutrino tilted by $\theta$ is left with the fraction $\cos\theta\simeq1-\theta^2/2\simeq1-|\mathbf h_K|^2/2\Delta_K^2$ of its lepton number. Each mode tilts it by its own angle, and averaged over the parcel the squares of these tilts add, whatever the phases. A neutrino thus depolarizes by
\begin{equation}
1-p\simeq\sum_K\frac{|\mathbf h_K|^2}{2\Delta_K^2}.
\label{eq:tilt}
\end{equation} We assume that the modes resonant at $v'$ fully depolarize the minority neutrinos there, and that their tilt subtracts the same lepton number from the majority side, since each mode conserves lepton number (End Matter). By these two simplifications of a shallow crossing, only the growth rates $\gamma_K$ change, and the growth ends as the minority side depolarizes. For a weak instability we can therefore find the mode resonant at $v'$, i.e., with ${\omega_R/k=v'}$, from $G$ alone (End Matter); with both assumptions, the depolarization of the end state is
\begin{equation}
\begin{gathered}
1-p=\int_{G(v')<0}\!\dd v'\,\frac{|G(v')|}{N(v')}\,\frac{B(v,v')}{(v-v')^2},\\
{\rm with}\quad N(v')=\int_{G(u)>0}\!\dd u\,G(u)\,\frac{B(u,v')}{(u-v')^2}.
\end{gathered}
\label{eq:closed}
\end{equation}
Here the ``form factor'' $B(v,v')=|1-v\Omega/K|^2$, with $\Omega$ and $K$ those of the mode resonant at $v'$, measures how strongly that mode couples to neutrinos of velocity $v$.

In Eq.~\eqref{eq:closed}, the majority side loses the lepton number of each minority slice $|G(v')|\,\dd v'$ in proportion to its tilt there, $G(v)B(v,v')/(v-v')^2$, and $N(v')$, the sum of these weights, encodes that the slice is removed exactly once. A mode resonant near the crossing strongly tilts many majority neutrinos, and so saturates at low power. Far from the crossing the depolarization falls off as the inverse square of the distance. Equation~\eqref{eq:closed} is first order in the tilt, and where the depolarization is not small we use $p=e^{-c\,\Phi}$, with $\Phi$ its right side and $c$ fixed by lepton-number conservation.

Equation~\eqref{eq:tilt} is simply the quasi-linear rate~\cite{Fiorillo:2026byh}, integrated once with the modes held fixed: for $|\Delta_K|\gg\gamma_K$, the time integral of $\Gamma$ is the sum of squared tilts above. In the resonant limit, the final power of each mode is fixed by the initial lepton number at its resonance~\cite{Fiorillo:2026byh}, and the majority side loses lepton number by absorbing waves off resonance~\cite{Fiorillo:2025npi}. Here we supply the majority-side profile in closed form. Each mode conserves lepton number, which holds term by term in their proof of global conservation~\cite{Fiorillo:2026byh}, so each mode must take from the majority side, by tilting it, the lepton number it removes at its resonance. This fixes the end state without time integration. The majority-side loss would reverse itself if the waves were damped or convected away adiabatically; the minority-side loss would not.

In the notation of Ref.~\cite{Bhattacharyya:2020jpj}, the depolarization factor is~$f^{\rm D}=(1-p)/2$. In retrospect, the core claim of that work holds for shallow crossings: the minority side depolarizes fully and the majority side partially, all constrained by lepton-number conservation. The underlying physics, the dephasing of spins across the box, turns out to be accurate. The precise depolarization profile can now be predicted, this step bolstered by the recently developed quasi-linear theory~\cite{Fiorillo:2026byh}. Equation~\eqref{eq:closed} replaces the series expansion up to linear order in $v$ of Ref.~\cite{Bhattacharyya:2020jpj}.

Figure~\ref{fig:closed} compares the closed form with a simulation for $G(v)=e^{-2(1-v)^2}-0.05$, which after one swing relaxes as quasi-linear theory~\cite{Fiorillo:2026byh} predicts (inset). The closed form is essentially as accurate as integrating quasi-linear theory. We have also tested it on simulations of other weak instabilities at shallow crossings, where it agrees with every relaxed case to within about~$6\%$ (rms) in $p$; for deeper crossings, beyond our approximations, it is typically within about~$5$--$10\%$ (End Matter).

{\bf \emph{Summary and outlook.}}---We have analyzed the fast instability from the pendulum to the end state using a picture of spins driven by waves. A pendulum is a single mode, and it breaks, as we show for two beams, because every other unstable mode grows while it waits. Two beams, we believe, only dephase. In a velocity continuum, the parcels relax at the quasi-linear rate, and for a weak instability at a shallow crossing the end state follows in closed form. It depends only on the initial $G$, since the modes stay at their initial frequencies and lepton-number conservation, mode by mode, fixes how far each grows. We believe the primary utility of these results is that they unify the broad literature into a single picture. Further, they provide physically transparent criteria for depolarization, and for shallow crossings the depolarization profile is predicted in closed form from initial data alone; this may be of practical use for supernova and neutron-star merger models.

\begin{acknowledgments}
{\bf \emph{Acknowledgments.}}---I acknowledge the support of the Department of Atomic Energy, Govt.\ of India, under Project Identification Numbers RTI-4012 and RTI-4013. 
\end{acknowledgments}

\section*{AI Use Disclosure}
I used Anthropic's Claude (Opus 5.5 and Fable 5.2) to digest the literature. I asked the questions and provided physical ideas and analytical arguments; they build on the literature and on my earlier work. Claude did algebra under my direction, and I checked it iteratively. Claude wrote and ran all the code. The one analytical result that Claude obtained without my intellectual input is the exact return fraction, Eq.~\eqref{eq:kappa}. After I guessed that the two-beam model is integrable, Claude found the integrable system in the mathematically demanding literature on nonlinear optics, digested it, adapted the proof to our equations and derived the formula, which I then checked. I drafted the text, and Claude helped me polish it extensively and keep it consistent across the~sections. I have checked the calculations, text, figures and code myself. I take responsibility for all of the~content.

\bibliographystyle{JHEP}
\bibliography{refs}

\providecommand{\href}[2]{#2}\begingroup\raggedright\begin{thebibliography}{10}

\bibitem{Pantaleone:1992eq}
J.~T. Pantaleone, \emph{{Neutrino oscillations at high densities}},
  \href{https://doi.org/10.1016/0370-2693(92)91887-F}{\emph{Phys. Lett. B}
  {\bfseries 287} (1992) 128}.

\bibitem{Samuel:1993uw}
S.~Samuel, \emph{{Neutrino oscillations in dense neutrino gases}},
  \href{https://doi.org/10.1103/PhysRevD.48.1462}{\emph{Phys. Rev. D}
  {\bfseries 48} (1993) 1462}.

\bibitem{Duan:2010bg}
H.~Duan, G.~M. Fuller and Y.-Z. Qian, \emph{{Collective Neutrino
  Oscillations}},
  \href{https://doi.org/10.1146/annurev.nucl.012809.104524}{\emph{Ann. Rev.
  Nucl. Part. Sci.} {\bfseries 60} (2010) 569}
  [\href{https://arxiv.org/abs/1001.2799}{{\ttfamily 1001.2799}}].

\bibitem{Richers:2022zug}
S.~Richers and M.~Sen, \emph{{Fast Flavor Transformations}},  in
  \emph{{Handbook of Nuclear Physics}} (I.~Tanihata, H.~Toki and T.~Kajino,
  eds.), pp.~1--17.
\newblock Springer, Singapore, 2022.
\newblock \href{https://arxiv.org/abs/2207.03561}{{\ttfamily 2207.03561}}.

\bibitem{Volpe:2023met}
M.~C. Volpe, \emph{{Neutrinos from dense environments: Flavor mechanisms,
  theoretical approaches, observations, and new directions}},
  \href{https://doi.org/10.1103/RevModPhys.96.025004}{\emph{Rev. Mod. Phys.}
  {\bfseries 96} (2024) 025004}
  [\href{https://arxiv.org/abs/2301.11814}{{\ttfamily 2301.11814}}].

\bibitem{Johns:2025mlm}
L.~Johns, S.~Richers and M.-R. Wu, \emph{{Neutrino Oscillations in
  Core-Collapse Supernovae and Neutron Star Mergers}},
  \href{https://doi.org/10.1146/annurev-nucl-121423-100853}{\emph{Ann. Rev.
  Nucl. Part. Sci.} {\bfseries 75} (2025) 399}
  [\href{https://arxiv.org/abs/2503.05959}{{\ttfamily 2503.05959}}].

\bibitem{Fiorillo:2026gzy}
D.~F.~G. Fiorillo, \emph{{Collective flavor conversion in dense neutrino
  plasmas}},  \href{https://arxiv.org/abs/2609.19256}{{\ttfamily 2609.19256}}.

\bibitem{Sawyer:2005jk}
R.~F. Sawyer, \emph{{Speed-up of neutrino transformations in a supernova
  environment}}, \href{https://doi.org/10.1103/PhysRevD.72.045003}{\emph{Phys.
  Rev. D} {\bfseries 72} (2005) 045003}
  [\href{https://arxiv.org/abs/hep-ph/0503013}{{\ttfamily hep-ph/0503013}}].

\bibitem{Sawyer:2015dsa}
R.~F. Sawyer, \emph{{Neutrino cloud instabilities just above the neutrino
  sphere of a supernova}},
  \href{https://doi.org/10.1103/PhysRevLett.116.081101}{\emph{Phys. Rev. Lett.}
  {\bfseries 116} (2016) 081101}
  [\href{https://arxiv.org/abs/1509.03323}{{\ttfamily 1509.03323}}].

\bibitem{Chakraborty:2016lct}
S.~Chakraborty, R.~S. Hansen, I.~Izaguirre and G.~Raffelt, \emph{{Self-induced
  neutrino flavor conversion without flavor mixing}},
  \href{https://doi.org/10.1088/1475-7516/2016/03/042}{\emph{JCAP} {\bfseries
  03} (2016) 042} [\href{https://arxiv.org/abs/1602.00698}{{\ttfamily
  1602.00698}}].

\bibitem{Dasgupta:2016dbv}
B.~Dasgupta, A.~Mirizzi and M.~Sen, \emph{{Fast neutrino flavor conversions
  near the supernova core with realistic flavor-dependent angular
  distributions}},
  \href{https://doi.org/10.1088/1475-7516/2017/02/019}{\emph{JCAP} {\bfseries
  02} (2017) 019} [\href{https://arxiv.org/abs/1609.00528}{{\ttfamily
  1609.00528}}].

\bibitem{Dasgupta:2017oko}
B.~Dasgupta and M.~Sen, \emph{{Fast Neutrino Flavor Conversion as Oscillations
  in a Quartic Potential}},
  \href{https://doi.org/10.1103/PhysRevD.97.023017}{\emph{Phys. Rev. D}
  {\bfseries 97} (2018) 023017}
  [\href{https://arxiv.org/abs/1709.08671}{{\ttfamily 1709.08671}}].

\bibitem{Johns:2019izj}
L.~Johns, H.~Nagakura, G.~M. Fuller and A.~Burrows, \emph{{Neutrino
  oscillations in supernovae: angular moments and fast instabilities}},
  \href{https://doi.org/10.1103/PhysRevD.101.043009}{\emph{Phys. Rev. D}
  {\bfseries 101} (2020) 043009}
  [\href{https://arxiv.org/abs/1910.05682}{{\ttfamily 1910.05682}}].

\bibitem{Padilla-Gay:2021haz}
I.~Padilla-Gay, I.~Tamborra and G.~G. Raffelt, \emph{{Neutrino Flavor Pendulum
  Reloaded: The Case of Fast Pairwise Conversion}},
  \href{https://doi.org/10.1103/PhysRevLett.128.121102}{\emph{Phys. Rev. Lett.}
  {\bfseries 128} (2022) 121102}
  [\href{https://arxiv.org/abs/2109.14627}{{\ttfamily 2109.14627}}].

\bibitem{Bhattacharyya:2020dhu}
S.~Bhattacharyya and B.~Dasgupta, \emph{{Late-time behavior of fast neutrino
  oscillations}},
  \href{https://doi.org/10.1103/PhysRevD.102.063018}{\emph{Phys. Rev. D}
  {\bfseries 102} (2020) 063018}
  [\href{https://arxiv.org/abs/2005.00459}{{\ttfamily 2005.00459}}].

\bibitem{Bhattacharyya:2020jpj}
S.~Bhattacharyya and B.~Dasgupta, \emph{{Fast Flavor Depolarization of
  Supernova Neutrinos}},
  \href{https://doi.org/10.1103/PhysRevLett.126.061302}{\emph{Phys. Rev. Lett.}
  {\bfseries 126} (2021) 061302}
  [\href{https://arxiv.org/abs/2009.03337}{{\ttfamily 2009.03337}}].

\bibitem{Wu:2021uvt}
M.-R. Wu, M.~George, C.-Y. Lin and Z.~Xiong, \emph{{Collective fast neutrino
  flavor conversions in a 1D box: Initial conditions and long-term evolution}},
  \href{https://doi.org/10.1103/PhysRevD.104.103003}{\emph{Phys. Rev. D}
  {\bfseries 104} (2021) 103003}
  [\href{https://arxiv.org/abs/2108.09886}{{\ttfamily 2108.09886}}].

\bibitem{Richers:2021nbx}
S.~Richers, D.~E. Willcox, N.~M. Ford and A.~Myers, \emph{{Particle-in-cell
  Simulation of the Neutrino Fast Flavor Instability}},
  \href{https://doi.org/10.1103/PhysRevD.103.083013}{\emph{Phys. Rev. D}
  {\bfseries 103} (2021) 083013}
  [\href{https://arxiv.org/abs/2101.02745}{{\ttfamily 2101.02745}}].

\bibitem{Richers:2021xtf}
S.~Richers, D.~Willcox and N.~Ford, \emph{{Neutrino fast flavor instability in
  three dimensions}},
  \href{https://doi.org/10.1103/PhysRevD.104.103023}{\emph{Phys. Rev. D}
  {\bfseries 104} (2021) 103023}
  [\href{https://arxiv.org/abs/2109.08631}{{\ttfamily 2109.08631}}].

\bibitem{Richers:2022bkd}
S.~Richers, H.~Duan, M.-R. Wu, S.~Bhattacharyya, M.~Zaizen, M.~George et~al.,
  \emph{{Code comparison for fast flavor instability simulations}},
  \href{https://doi.org/10.1103/PhysRevD.106.043011}{\emph{Phys. Rev. D}
  {\bfseries 106} (2022) 043011}
  [\href{https://arxiv.org/abs/2205.06282}{{\ttfamily 2205.06282}}].

\bibitem{Zaizen:2023ihz}
M.~Zaizen and H.~Nagakura, \emph{{Characterizing quasisteady states of fast
  neutrino-flavor conversion by stability and conservation laws}},
  \href{https://doi.org/10.1103/PhysRevD.107.123021}{\emph{Phys. Rev. D}
  {\bfseries 107} (2023) 123021}
  [\href{https://arxiv.org/abs/2304.05044}{{\ttfamily 2304.05044}}].

\bibitem{Nagakura:2022kic}
H.~Nagakura and M.~Zaizen, \emph{{Time-Dependent and Quasisteady Features of
  Fast Neutrino-Flavor Conversion}},
  \href{https://doi.org/10.1103/PhysRevLett.129.261101}{\emph{Phys. Rev. Lett.}
  {\bfseries 129} (2022) 261101}
  [\href{https://arxiv.org/abs/2206.04097}{{\ttfamily 2206.04097}}].

\bibitem{Bhattacharyya:2022eed}
S.~Bhattacharyya and B.~Dasgupta, \emph{{Elaborating the ultimate fate of fast
  collective neutrino flavor oscillations}},
  \href{https://doi.org/10.1103/PhysRevD.106.103039}{\emph{Phys. Rev. D}
  {\bfseries 106} (2022) 103039}
  [\href{https://arxiv.org/abs/2205.05129}{{\ttfamily 2205.05129}}].

\bibitem{Zaizen:2022cik}
M.~Zaizen and H.~Nagakura, \emph{{Simple method for determining asymptotic
  states of fast neutrino-flavor conversion}},
  \href{https://doi.org/10.1103/PhysRevD.107.103022}{\emph{Phys. Rev. D}
  {\bfseries 107} (2023) 103022}
  [\href{https://arxiv.org/abs/2211.09343}{{\ttfamily 2211.09343}}].

\bibitem{Xiong:2023vcm}
Z.~Xiong, M.-R. Wu, S.~Abbar, S.~Bhattacharyya, M.~George and C.-Y. Lin,
  \emph{{Evaluating approximate asymptotic distributions for fast neutrino
  flavor conversions in a periodic 1D box}},
  \href{https://doi.org/10.1103/PhysRevD.108.063003}{\emph{Phys. Rev. D}
  {\bfseries 108} (2023) 063003}
  [\href{https://arxiv.org/abs/2307.11129}{{\ttfamily 2307.11129}}].

\bibitem{Richers:2024zit}
S.~Richers, J.~Froustey, S.~Ghosh, F.~Foucart and J.~Gomez,
  \emph{{Asymptotic-state prediction for fast flavor transformation in neutron
  star mergers}},
  \href{https://doi.org/10.1103/PhysRevD.110.103019}{\emph{Phys. Rev. D}
  {\bfseries 110} (2024) 103019}
  [\href{https://arxiv.org/abs/2409.04405}{{\ttfamily 2409.04405}}].

\bibitem{Goimil-Garcia:2025ozm}
M.~Goimil-Garc{\'\i}a and I.~Tamborra, \emph{{Steady state of fast-oscillating
  neutrinos in an inhomogeneous medium}},
  \href{https://doi.org/10.1103/gdg9-rzns}{\emph{Phys. Rev. D} {\bfseries 112}
  (2025) 103011} [\href{https://arxiv.org/abs/2509.22805}{{\ttfamily
  2509.22805}}].

\bibitem{Xiong:2024pue}
Z.~Xiong, M.-R. Wu, M.~George and C.-Y. Lin, \emph{{Robust Integration of Fast
  Flavor Conversions in Classical Neutrino Transport}},
  \href{https://doi.org/10.1103/PhysRevLett.134.051003}{\emph{Phys. Rev. Lett.}
  {\bfseries 134} (2025) 051003}
  [\href{https://arxiv.org/abs/2403.17269}{{\ttfamily 2403.17269}}].

\bibitem{Wang:2025nii}
T.~Wang and A.~Burrows, \emph{{The Effect of the Fast-Flavor Instability on
  Core-Collapse Supernova Models}},
  \href{https://arxiv.org/abs/2503.04896}{{\ttfamily 2503.04896}}.

\bibitem{Duan:2008fd}
H.~Duan, G.~M. Fuller and Y.-Z. Qian, \emph{{Symmetries in collective neutrino
  oscillations}},
  \href{https://doi.org/10.1088/0954-3899/36/10/105003}{\emph{J. Phys. G}
  {\bfseries 36} (2009) 105003}
  [\href{https://arxiv.org/abs/0808.2046}{{\ttfamily 0808.2046}}].

\bibitem{Martin:2019gxb}
J.~D. Martin, C.~Yi and H.~Duan, \emph{{Dynamic fast flavor oscillation waves
  in dense neutrino gases}},
  \href{https://doi.org/10.1016/j.physletb.2019.135088}{\emph{Phys. Lett. B}
  {\bfseries 800} (2020) 135088}
  [\href{https://arxiv.org/abs/1909.05225}{{\ttfamily 1909.05225}}].

\bibitem{Duan:2021woc}
H.~Duan, J.~D. Martin and S.~Omanakuttan, \emph{{Flavor isospin waves in
  one-dimensional axisymmetric neutrino gases}},
  \href{https://doi.org/10.1103/PhysRevD.104.123026}{\emph{Phys. Rev. D}
  {\bfseries 104} (2021) 123026}
  [\href{https://arxiv.org/abs/2110.02286}{{\ttfamily 2110.02286}}].

\bibitem{Fiorillo:2023hlk}
D.~F.~G. Fiorillo and G.~G. Raffelt, \emph{{Flavor solitons in dense neutrino
  gases}}, \href{https://doi.org/10.1103/PhysRevD.107.123024}{\emph{Phys. Rev.
  D} {\bfseries 107} (2023) 123024}
  [\href{https://arxiv.org/abs/2303.12143}{{\ttfamily 2303.12143}}].

\bibitem{Liu:2025muc}
J.~Liu, L.~Johns, H.~Nagakura, M.~Zaizen and S.~Yamada, \emph{{Dynamical
  equilibria of fast neutrino flavor conversion}},
  \href{https://doi.org/10.1103/ydrn-np36}{\emph{Phys. Rev. D} {\bfseries 114}
  (2026) L041306} [\href{https://arxiv.org/abs/2509.26418}{{\ttfamily
  2509.26418}}].

\bibitem{Fiorillo:2025npi}
D.~F.~G. Fiorillo and G.~G. Raffelt, \emph{{Collective Flavor Conversions Are
  Interactions of Neutrinos with Quantized Flavor Waves}},
  \href{https://doi.org/10.1103/PhysRevLett.134.211003}{\emph{Phys. Rev. Lett.}
  {\bfseries 134} (2025) 211003}
  [\href{https://arxiv.org/abs/2502.06935}{{\ttfamily 2502.06935}}].

\bibitem{Izaguirre:2016gsx}
I.~Izaguirre, G.~Raffelt and I.~Tamborra, \emph{{Fast Pairwise Conversion of
  Supernova Neutrinos: A Dispersion-Relation Approach}},
  \href{https://doi.org/10.1103/PhysRevLett.118.021101}{\emph{Phys. Rev. Lett.}
  {\bfseries 118} (2017) 021101}
  [\href{https://arxiv.org/abs/1610.01612}{{\ttfamily 1610.01612}}].

\bibitem{Capozzi:2017gqd}
F.~Capozzi, B.~Dasgupta, E.~Lisi, A.~Marrone and A.~Mirizzi, \emph{{Fast flavor
  conversions of supernova neutrinos: Classifying instabilities via dispersion
  relations}}, \href{https://doi.org/10.1103/PhysRevD.96.043016}{\emph{Phys.
  Rev. D} {\bfseries 96} (2017) 043016}
  [\href{https://arxiv.org/abs/1706.03360}{{\ttfamily 1706.03360}}].

\bibitem{Yi:2019hrp}
C.~Yi, L.~Ma, J.~D. Martin and H.~Duan, \emph{{Dispersion relation of the fast
  neutrino oscillation wave}},
  \href{https://doi.org/10.1103/PhysRevD.99.063005}{\emph{Phys. Rev. D}
  {\bfseries 99} (2019) 063005}
  [\href{https://arxiv.org/abs/1901.01546}{{\ttfamily 1901.01546}}].

\bibitem{Fiorillo:2024bzm}
D.~F.~G. Fiorillo and G.~G. Raffelt, \emph{{Theory of neutrino fast flavor
  evolution. Part I. Linear response theory and stability conditions}},
  \href{https://doi.org/10.1007/JHEP08(2024)225}{\emph{JHEP} {\bfseries 08}
  (2024) 225} [\href{https://arxiv.org/abs/2406.06708}{{\ttfamily
  2406.06708}}].

\bibitem{Fiorillo:2024qbl}
D.~F.~G. Fiorillo and G.~G. Raffelt, \emph{{Fast Flavor Conversions at the Edge
  of Instability in a Two-Beam Model}},
  \href{https://doi.org/10.1103/PhysRevLett.133.221004}{\emph{Phys. Rev. Lett.}
  {\bfseries 133} (2024) 221004}
  [\href{https://arxiv.org/abs/2403.12189}{{\ttfamily 2403.12189}}].

\bibitem{Fiorillo:2026byh}
D.~F.~G. Fiorillo and G.~G. Raffelt, \emph{{Quasilinear Theory of Fast Flavor
  Instabilities}}, \href{https://doi.org/10.1103/f1dk-yk6g}{\emph{Phys. Rev.
  Lett.} {\bfseries 137} (2026) 171001}
  [\href{https://arxiv.org/abs/2603.28854}{{\ttfamily 2603.28854}}].

\bibitem{Johns:2023jjt}
L.~Johns, \emph{{Thermodynamics of oscillating neutrinos}},
  \href{https://doi.org/10.1103/y8qs-w8lq}{\emph{Phys. Rev. D} {\bfseries 112}
  (2025) 063032} [\href{https://arxiv.org/abs/2306.14982}{{\ttfamily
  2306.14982}}].

\bibitem{Johns:2025yxa}
L.~Johns and A.~Kost, \emph{{Local-equilibrium theory of neutrino
  oscillations}},  \href{https://arxiv.org/abs/2506.03271}{{\ttfamily
  2506.03271}}.

\bibitem{Dasgupta:2026prd}
B.~Dasgupta, \emph{{Fast Flavor Conversion: Pendulum Breakup, Depolarization
  Window, and End State}}, {\emph{companion paper} (2026) \unskip}.

\bibitem{Morinaga:2021vmc}
T.~Morinaga, \emph{{Fast neutrino flavor instability and neutrino flavor lepton
  number crossings}},
  \href{https://doi.org/10.1103/PhysRevD.105.L101301}{\emph{Phys. Rev. D}
  {\bfseries 105} (2022) L101301}
  [\href{https://arxiv.org/abs/2103.15267}{{\ttfamily 2103.15267}}].

\bibitem{Dasgupta:2021gfs}
B.~Dasgupta, \emph{{Collective Neutrino Flavor Instability Requires a
  Crossing}}, \href{https://doi.org/10.1103/PhysRevLett.128.081102}{\emph{Phys.
  Rev. Lett.} {\bfseries 128} (2022) 081102}
  [\href{https://arxiv.org/abs/2110.00192}{{\ttfamily 2110.00192}}].

\bibitem{Dasgupta:2025quc}
B.~Dasgupta and D.~Mukherjee, \emph{{Sufficient and necessary conditions for
  collective neutrino instability: Fast, slow, and mixed}},
  \href{https://doi.org/10.1103/bqkr-rcwk}{\emph{Phys. Rev. D} {\bfseries 112}
  (2025) 123049} [\href{https://arxiv.org/abs/2505.03886}{{\ttfamily
  2505.03886}}].

\bibitem{Fiorillo:2026att}
D.~F.~G. Fiorillo and G.~G. Raffelt, \emph{{Single-wave solutions of the
  neutrino fast flavor system. Part II. Weak instabilities and their resonant
  behavior}}, \href{https://doi.org/10.1007/JHEP06(2026)112}{\emph{JHEP}
  {\bfseries 06} (2026) 112}
  [\href{https://arxiv.org/abs/2601.18880}{{\ttfamily 2601.18880}}].

\bibitem{Vedenov:1961}
A.~A. Vedenov, E.~P. Velikhov and R.~Z. Sagdeev, \emph{{Stability of plasma}},
  \href{https://doi.org/10.1070/PU1961v004n02ABEH003341}{\emph{Sov. Phys. Usp.}
  {\bfseries 4} (1961) 332}.

\bibitem{Drummond:1962}
W.~E. Drummond and D.~Pines, \emph{{Non-linear stability of plasma
  oscillations}}, {\emph{Nucl. Fusion Suppl.} {\bfseries 3} (1962) 1049}.

\bibitem{Tratnik:1987ps}
M.~V. Tratnik and J.~E. Sipe, \emph{{Polarization solitons}},
  \href{https://doi.org/10.1103/PhysRevLett.58.1104}{\emph{Phys. Rev. Lett.}
  {\bfseries 58} (1987) 1104}.

\bibitem{Zakharov:1987pd}
V.~E. Zakharov and A.~V. Mikhailov, \emph{{Polarization domains in nonlinear
  optics}}, {\emph{JETP Lett.} {\bfseries 45} (1987) 349}.

\bibitem{Zakharov:1973pp}
V.~E. Zakharov and A.~V. Mikhailov, \emph{{Relativistically Invariant
  Two-Dimensional Models in Field Theory Integrable by the Inverse Problem
  Technique}}, {\emph{Sov. Phys. JETP} {\bfseries 47} (1978) 1017}.

\bibitem{Bloch:1946zza}
F.~Bloch, \emph{{Nuclear Induction}},
  \href{https://doi.org/10.1103/PhysRev.70.460}{\emph{Phys. Rev.} {\bfseries
  70} (1946) 460}.

\bibitem{Bloembergen:1948}
N.~Bloembergen, E.~M. Purcell and R.~V. Pound, \emph{{Relaxation Effects in
  Nuclear Magnetic Resonance Absorption}},
  \href{https://doi.org/10.1103/PhysRev.73.679}{\emph{Phys. Rev.} {\bfseries
  73} (1948) 679}.

\bibitem{Fiorillo:2024uki}
D.~F.~G. Fiorillo and G.~G. Raffelt, \emph{{Theory of neutrino fast flavor
  evolution. Part II. Solutions at the edge of instability}},
  \href{https://doi.org/10.1007/JHEP12(2024)205}{\emph{JHEP} {\bfseries 12}
  (2024) 205} [\href{https://arxiv.org/abs/2409.17232}{{\ttfamily
  2409.17232}}].

\end{thebibliography}\endgroup

\clearpage
\section*{End Matter}

{\bf \emph{Lab frame and corotating frame.}}---Equation~\eqref{eq:eom} is written in the lab frame, where a mode is the wave~$e^{\ii(Kx-\Omega t)}$. The frozen longitudinal field makes a neutrino of velocity $v$ precess about $\ethree$ at $G_0-vG_1$. A global phase, a rotation of the transverse axes by the angle $G_0t-G_1x$, removes this precession for all velocities at once, and a mode $e^{\ii(Kx-\Omega t)}$ becomes $e^{\ii(kx-\omega t)}$, with
\begin{equation}
k=K+G_1,\qquad \omega=\Omega+G_0=\omega_R+\ii\gamma,
\label{eq:shifts}
\end{equation}
the constant shift of $(K,\Omega)$ of Refs.~\cite{Izaguirre:2016gsx,Capozzi:2017gqd}. Figure~\ref{fig:spins}(a) and the sums over modes use these shifted variables. Along the path of a neutrino, $\mathbf h_K$ then rotates at $kv-\omega_R$, and in the frame corotating with it, with axes $\tilde{\mathbf e}_1$ and $\tilde{\mathbf e}_2$,~$\mathbf h_K$ is static and the rotation adds the longitudinal field~$\Delta_K\ethree$ of $\tilde\vH$. The tilde marks these corotating axes and the effective field.

{\bf \emph{Exact return fraction for two beams.}}---We mark each mode by the point $z=k+\ii\gamma$; for two beams the unstable modes lie on the circle $z=2\sqrt{ab}\,e^{\ii\vartheta}$ and the stable ones on the real axis. As $\varepsilon\to0$ the pendulum has an infinitely long wait and thus only a single swing; a sideband passes through it as the same mode, multiplied by a transmission factor $F(z_s)$, just as a wave crosses a reflectionless $\mathrm{sech}^2$ well in quantum mechanics. $F$ depends analytically on $z_s$. A stable mode only has its phase shifted, so $|F|=1$ on the real axis. At $z_s=z_K$ the sideband is the pendulum shifted in time, so $F$ vanishes there. The zero is in fact a double zero, because a linear mode is quadratic in the eigenfunctions of the associated scattering problem, and it is the only zero, because the swing is a single soliton. Up to a phase, therefore, ${F=[(z_s-z_K)/(z_s-\bar z_K)]^2}$, and $\kappa=|F|$ is Eq.~\eqref{eq:kappa}.

{\bf \emph{Golden rule from the parcel average.}}---We remove the precession about the longitudinal field by the shift above, so that the field is the transverse $\mathbf h(t)$ alone, and split a flavor vector into $\vP^\parallel=M\ethree$ and $\vP^\perp$. Since the cross product of two transverse vectors is longitudinal, the equation of motion gives ${\dot\vP^\perp=\mathbf h\times\vP^\parallel}$ and $\dot\vP^\parallel=\mathbf h\times\vP^\perp$. To first order in $\mathbf h$, $\vP^\perp(t)=\int^t\dd t'\,\mathbf h(t')\times\vP^\parallel$, and so to second order
\begin{equation}
\dot M=-M\int_0^\infty\!\dd\tau\,\mathbf h(t)\cdot\mathbf h(t-\tau).
\label{eq:Mdot}
\end{equation}
A member with initial position~$x_0$ is driven by the transverse field, which we write as a complex number,
\begin{equation}
\mathfrak h(t)=\sum_K\mathfrak h_K(t)\,e^{\ii(kx_0-\Delta_Kt)},
\label{eq:hcomplex}
\end{equation}
where each amplitude grows as~$e^{\gamma_Kt}$. Then $\mathbf h(t)\cdot\mathbf h(t-\tau)$ is the real part of $\mathfrak h(t)\,\mathfrak h^*(t-\tau)$, whose parcel average is
\begin{equation}
\langle \mathfrak h(t)\,\mathfrak h^*(t-\tau)\rangle=\sum_K|\mathfrak h_K(t)|^2\,e^{-(\ii\Delta_K+\gamma_K)\tau},
\label{eq:paravg}
\end{equation}
and the integral over $\tau$ gives the Lorentzian of Eq.~\eqref{eq:qlt}.

Each mode conserves lepton number on its own. With $|\mathbf h_K|^2=y_KB_K$, where $y_K$ is the power of the mode and~$B_K$ its form factor, its contribution to the loss satisfies
\begin{equation}
\int\dd v\,G\,B_K\,\frac{\gamma_K}{\Delta_K^2+\gamma_K^2}=0
\label{eq:neutral}
\end{equation}
for every unstable mode. This is because the dispersion relation makes $\int\dd v\,G B_K/(\omega_K-kv)=1-|\Omega_K/K|^2$ real, with the complex $\omega_K=\Omega_K+G_0$, as in the proof of global conservation in Ref.~\cite{Fiorillo:2026byh}, where it actually holds term by term, not just in the sum, and we use it mode by mode.

\begin{figure}[t]
\includegraphics[width=\columnwidth]{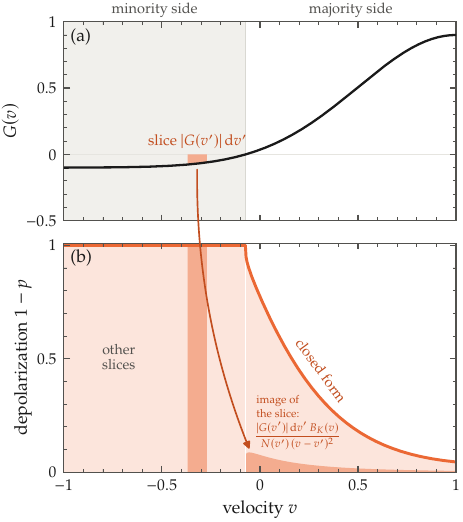}
\caption{One minority slice and its image on the majority side, from Eqs.~\eqref{eq:closed} and~\eqref{eq:kres}, for $G=e^{-2(1-v)^2}-0.1$. (a) Initial distribution, with a velocity slice. (b) Depolarization $1-p$. Each minority-side slice is emptied ($1-p=1$) and leaves an image, its share of~$1-p$ on the majority side; the images of all slices add up to~$1-p$. The slice of (a) and its image are in the darker tint.}
\label{fig:profile}
\end{figure}

{\bf \emph{Closed form for the depolarization profile.}}---We assume $\gamma\ll|k|$, so that each minority velocity $v'$ has one resonant mode, with $\omega_R=kv'$, and so ${\Delta_K=k(v'-v)}$. With $|\mathbf h_K|^2=y_KB_K$, Eq.~\eqref{eq:tilt} becomes $1-p\simeq\sum_Ky_KB_K/[2k^2(v-v')^2]$. We assume that the modes resonant within $\dd v'$ fully depolarize the minority slice $|G(v')|\,\dd v'$, so that by Eq.~\eqref{eq:neutral} their tilt takes the same lepton number from the majority side; we neglect the off-resonant minority neutrinos, which change $p$ by about~$1\%$ (rms) for Fig.~\ref{fig:closed},
\begin{equation}
\begin{aligned}|G(v')|\,\dd v'&=\frac{y_K}{2k^2}\int_{G(u)>0}\!\dd u\,G(u)\,\frac{B_K(u)}{(u-v')^2}\\&=\frac{y_K}{2k^2}\,N(v'),\end{aligned}
\label{eq:budget}
\end{equation}
where $y_K$ is now their total power. Inserting $y_K/2k^2$ from Eq.~\eqref{eq:budget} into~$1-p$, the factor~$k^2$ cancels, and summing over modes, i.e., integrating over~$v'$, gives Eq.~\eqref{eq:closed}. Each minority slice thus leaves an image on the majority side, and the depolarization profile $1-p$ is the sum of these images (Fig.~\ref{fig:profile}).

To evaluate Eq.~\eqref{eq:closed} one needs the mode resonant at each velocity $v'$. The dispersion relation~\cite{Izaguirre:2016gsx} reads ${(I_0-1)(I_2+1)=I_1^2}$, with~${I_n=\int\dd v\,v^nG/(\omega-kv)}$. At $\omega=kv'$, and neglecting $\gamma$ relative to $|k|$, the resonant parts of the $I_n$ cancel in the real part of the dispersion relation, which then contains only $J_n/k$, with the principal values $J_n=\mathcal P\!\int\dd v\,v^nG/(v'-v)$. The dispersion relation then becomes a quadratic~\cite{Yi:2019hrp,Fiorillo:2024uki},
\begin{equation}
k=\tfrac12\Big[J_0-J_2\pm\sqrt{(J_0+J_2)^2-4J_1^2}\Big].
\label{eq:kres}
\end{equation}
Where the discriminant is negative, near the edge of the minority side (for Fig.~\ref{fig:closed}, $v'\lesssim-0.87$; this edge region holds less than~$25\%$ of the total $I_-$), no neutrino is resonant with the fastest modes, and we set the discriminant to zero, i.e., we assign these slices the form factor of the edge mode, where the two roots merge. Of the two roots we take the one of larger $|k|$. This picks a growing mode resonant within about one width~$\gamma/|k|$ of~$v'$. The form factor then follows from $\Omega=kv'-G_0$ and $K=k-G_1$, and everything comes from the moments $G_0$ and $G_1$ and the principal values $J_0$, $J_1$ and $J_2$ of the initial $G$. If we take the modes from the end state instead, replacing~$G$ by~$Gp$ in $G_1$ and $J_n$ and iterating $p$ to a fixed point, the discriminant is never negative for a single crossing; we always find a mode.

{\bf \emph{Numerical tests.}}---All computations use Python with NumPy and SciPy. The codes that generate the data shown in the main text are provided on GitHub~\href{https://github.com/basudasgupta/fast-flavor-depolarization}{\faGithub} at \url{https://github.com/basudasgupta/fast-flavor-depolarization}.

For Fig.~\ref{fig:sideband} we take $a=1$, $b=0.5$, the main mode at $k=0$, a seed $\varepsilon=10^{-3}$, and $27$ values of $q$ from~$0.05$ to~$2.6$. We integrate the pendulum and its linearized perturbations over one period with SciPy's \texttt{solve\_ivp}, at relative tolerance $10^{-10}$, and remove the rotation of the transverse axes accumulated over the period. The eigenvalues of the time-evolution matrix of the perturbations over one period of the pendulum, from NumPy's \texttt{linalg.eigvals}, give $\lambda=\ln\rho/T$, with $\rho$ taken as the largest modulus. Tighter tolerances change $\lambda$ by less than $1\%$ inside the band, except at the smallest $q$, where the relative error is larger. The inset is a two-beam simulation with~$L=8$ ($3$ band modes), solved by a split-step method like that described below, on $160$ grid points with time step $0.005$, with the main pendulum mode seeded at~$10^{-2}$ and the sideband at~$10^{-14}$.

In Fig.~\ref{fig:closed}, for the simulations we solve Eq.~\eqref{eq:eom} using our own second-order split-step method: streaming is done exactly in Fourier space with NumPy's \texttt{fft.rfft} and \texttt{fft.irfft}, and precession is an exact rotation about the field at the midpoint of the step. The box has $L=400$ ($59$ band modes), $1024\times128$ points in $x$ and $v$, time step $0.1$ and seed noise of relative amplitude $10^{-6}$. We average~$p$ over $250<t<400$ as an estimate for the settled value of $p$, before the recurrence time ($t\approx610$) of the velocity grid; total lepton number is conserved to~$2\times10^{-4}$ of $I_-$. In a convergence test from a $512\times128$ grid, with one noise realization and~$p$ averaged over $250<t<550$, doubling the spatial or the velocity grid twice, or halving the time step twice, changes $p$ on the majority side by about~$3\times10^{-4}$ at most (companion paper~\cite{Dasgupta:2026prd}); a different realization changes it by about~$2\times10^{-3}$. For the quasi-linear curve we integrate Eq.~\eqref{eq:qlt} for the same modes and velocity bins, from the seed power, following the frequency of each mode by Newton's method on the dispersion relation, and switch a mode off once its growth rate falls below $2\times10^{-4}$. We evaluate Eqs.~\eqref{eq:closed} and~\eqref{eq:kres} on these bins by the midpoint rule, and find the normalization factor $c$ for the profile using SciPy's \texttt{brentq}.

We have also run simulations with the same solver for single-crossed distributions of several shapes, shallow and deeper, to test Eqs.~\eqref{eq:window} and~\eqref{eq:closed}. We count only weakly unstable simulations, with $\gamma<|k|$ for the fastest mode, as both equations assume. We call a simulation relaxed if the lepton number left on the minority side, averaged over $125<t\gamma_{\max}<150$, with $\gamma_{\max}$ the growth rate of the fastest mode, and over the realizations of the seed noise, is below $15\%$ of its initial value in magnitude. A box with a single band mode holds a single wave and does not test relaxation. In the ratios we use, Eq.~\eqref{eq:window} reads~$\NB\gamma/|k|S\gtrsim\nobreak1$ and~$\gamma/|k|S\lesssim1$. Of the simulations whose box holds more than one band mode, none relaxed for $\NB\gamma/|k|S<1$, all relaxed for~$\NB\gamma/|k|S\ge3$ and~$\gamma/|k|S<1.5$, and Eq.~\eqref{eq:window} with both constants set to~$2$, i.e., relaxation for~$\NB\gamma/|k|S>2$ and~$\gamma/|k|S<2$, holds in most. Near the lower limit of the window criterion, a simulation that does not relax is left with minority lepton number of the original sign; near the upper limit, of the opposite sign. For $I_-/I_+<0.2$ the closed form is within about $6\%$ ($G$-weighted rms over the majority side) of every relaxed simulation, and for $I_-/I_+$ from~$0.2$ to~$0.6$ it is typically within~$5$--$10\%$, and at most $12\%$. The companion paper~\cite{Dasgupta:2026prd} presents the full set of simulations and these tests in detail.

\end{document}